\documentclass[aps,prd,onecolumn,nofootinbib,showkeys]{revtex4-1}

\usepackage[T1]{fontenc}
\usepackage[utf8]{inputenc}
\usepackage{amsmath,amssymb,amsfonts,bm}
\usepackage{graphicx}
\usepackage{subcaption}
\usepackage{booktabs}
\usepackage{float}
\usepackage{hyperref}
\usepackage{array}
\usepackage{multirow}

\begin{document}

\title{Energy Extraction via Magnetic Reconnection from a Ghosh–Kumar Black Hole with Circular Orbits and Plunging Plasma}

\author{W. J. Xu}
\author{J. G. He}
\author{Q. Q. Jiang}
\email{qqjiangphys@yeah.net}
\author{X. G. Lan}
\email{xglan@cwnu.edu.cn}
\affiliation{Institute of Theoretical Physics, China West Normal University, Nanchong 637009, China}

\date{\today}

\begin{abstract}
Magnetic reconnection rapidly converts magnetic energy into plasma kinetic energy and has been proposed as a viable route for extracting the rotational energy of a black hole. Working within the framework of nonlinear electrodynamics, we study the feasibility of energy extraction via magnetic reconnection around a magnetically charged rotating Ghosh-Kumar black hole, and compare two plasma kinematics: circular orbits and plunging infall. After deriving the extraction conditions in the zero-angular-momentum-observer frame, we compute the parameter regions that permit extraction together with the corresponding power and efficiency, and compare them with the Blandford-Znajek (BZ) mechanism. The magnetic charge acts on the parameter space in two opposite ways. For $\sigma=100$ it lowers the minimum spin for circular orbits only slightly, from $0.853$ to $0.833$, but suppresses the maximum allowed spin from $0.995$ to $0.958$. For plunging plasma the minimum spin falls to $0.29$, while the peak power rises from $0.065$ to $0.246$ and the peak efficiency from $1.020$ to $1.089$. At $a=0.9$ and $r=1.6$ the power ratio of the plunging region is $P/P_{BZ}\approx0.943$, more than five times that of the circular case ($0.170$), although both lie below the BZ benchmark. These results indicate that the reduced spin threshold originates from the plunging motion rather than from the magnetic charge. Plunging plasma lowers the minimum spin to about one third of the circular-orbit value and raises both the peak power and the peak efficiency, although the reconnection power remains below the BZ benchmark at moderate spin.
\end{abstract}


\maketitle
\tableofcontents

\section{Introduction}
\label{sec:intro}

The extraction of energy from rotating black holes has long been a central
problem in relativistic astrophysics. The Blandford-Znajek (BZ) mechanism
transports energy outwards through electromagnetic processes near the horizon
and is widely invoked to explain high-energy phenomena such as active galactic
nuclei and gamma-ray bursts~\cite{Blandford1977}. The Penrose process takes a
different route: it exploits negative-energy particles inside the ergosphere so
that the escaping particle gains extra energy, thereby draining the rotational
energy of the hole~\cite{Penrose1969}. Both mechanisms share a common limitation:
they demand a fairly large spin, and their efficiency drops rapidly once the
spin decreases. Finding an extraction channel that does not rely on high spin is
therefore well motivated.

Magnetic reconnection is the process by which field lines in a magnetized plasma
reconnect and magnetic energy is rapidly converted into particle kinetic
energy. Its macroscopic picture was first given by Sweet and Parker~\cite{Sweet1958,Parker1963},
after which Petschek proposed a faster reconnection mechanism~\cite{Petschek1964};
the relativistic counterpart was established by Lyubarsky~\cite{Lyubarsky2005}.
Observations of polarized radiation from M87* by the Event Horizon Telescope (EHT)
have further confirmed the presence of magnetic fields near black
holes~\cite{Akiyama2021}, which gives a clear observational basis for studying
reconnection in black-hole magnetospheres. Unlike the BZ mechanism, magnetic
reconnection operates near current sheets and converts the stored magnetic
energy into plasma kinetic energy through the reconnection of field lines.

Comisso and Asenjo first showed, in Kerr spacetime, that the power extracted
through magnetic reconnection can exceed that of the BZ mechanism under typical
conditions~\cite{Comisso2021}. The result has since been extended to a variety of
black-hole backgrounds, including nonlinear-electrodynamic, regular,
modified-gravity, supergravity and higher-dimensional solutions~\cite{Figliolia2026,Vishvakarma2026,Liu2026,Wang2026d,Suleiman2026,Eshtursunov2026}.
Although the thresholds reported differ, they generally still require a
relatively high spin, rarely falling below $0.5$. Searching for spacetimes that
can further lower this threshold is a direction worth pursuing.

Nonlinear electrodynamics provides a natural framework for constructing regular
and magnetically charged black holes. Born and Infeld first proposed the
theory~\cite{Born1934}; the Bardeen black hole was subsequently interpreted as a
magnetic monopole in nonlinear electrodynamics~\cite{AyonBeato1998}, and a series
of regular black-hole solutions was constructed~\cite{Hayward2006,Balart2014,Bambi2013,Azreg2014},
so that nonlinear electrodynamics became a standard framework for removing
singularities. In recent years the Ghosh-Kumar (GK) rotating magnetically
charged black hole proposed by Ghosh and Walia has attracted wide
attention~\cite{Ghosh2021}. It arises from the coupling of nonlinear
electrodynamics to gravity and is characterized by its mass, spin and magnetic
charge. The shadow, photon ring and accretion-disk image of this black hole have
been studied~\cite{Kumar2020,Yang2025}, and its optical features differ markedly
from those of Kerr; its superradiant scattering has also been
analysed~\cite{Karmarkar2025}, indicating that the magnetic charge has a
non-negligible influence on energy extraction.

It is worth noting that the ergosphere boundary of the GK black hole no longer
depends explicitly on the spin but is fixed by the magnetic charge alone,
$r_{E}=\sqrt{4M^{2}-q^{2}}$; even for an almost static hole, the ergosphere
persists as long as the magnetic charge is non-zero. Once the existence of the
ergosphere is decoupled from the spin, how does the spin threshold required for
energy extraction change? Does the magnetic charge reshape the accessible
parameter space by relaxing the low-spin side, or by compressing the high-spin
side? Re-examining magnetic reconnection in the GK background can answer these
two questions.

Furthermore, most existing studies of energy extraction via magnetic
reconnection assume that the plasma moves on circular orbits outside the photon
sphere. In the plunging region near the black hole, namely the region inside the
innermost stable circular orbit (ISCO), the plasma carries a substantial radial
motion, and the extraction conditions differ from those of circular
orbits~\cite{Chen2024}. Analyses of the plunging region have since been extended
to a range of backgrounds, including Kerr, Kerr-Bertotti-Robinson, accelerating
Kerr, wormhole, non-Kerr and higher-dimensional spacetimes~\cite{Shen2024,Zeng2025b,Wang2025b,Wang2026a,Wang2026d,Eshtursunov2026},
and consistently show that plunging plasma extracts energy more efficiently than
circular plasma.

In the GK black hole, however, magnetic reconnection in the plunging region has
not yet been analysed systematically, and the influence of the magnetic charge on
the extraction threshold and efficiency remains to be clarified. Recent work has
further shown that reconnection in the plunging region leaves a resolvable
imprint on millimetre-band radiation~\cite{Zhou2026}, which provides a way to
test this picture through light curves and polarization.

Motivated by these considerations, we study energy extraction via magnetic
reconnection around the GK magnetically charged rotating black hole, treating
circular and plunging plasma on the same footing. We derive the extraction
conditions in the zero-angular-momentum-observer (ZAMO) frame~\cite{Bardeen1972},
describe geodesic motion with the Carter constant and Mino time~\cite{Mino2003,Carter1968},
determine the parameter space that permits extraction, and compute the
corresponding power and efficiency, which we then compare with the BZ mechanism.
In particular, we analyse how the magnetic charge $q$ and the spin $a$ affect
the extraction threshold, examine the differences between the circular and
plunging regions, and discuss whether the hole can still release energy
efficiently at low spin.

The paper is organized as follows. Section~\ref{sec:metric} introduces the
spacetime geometry, horizons, ergosphere and geodesic properties of the GK black
hole. Section~\ref{sec:circular} discusses the reconnection process, the
parameter space, and the power and efficiency for circular orbits.
Section~\ref{sec:plunging} studies energy extraction in the plunging region, and
Section~\ref{sec:conclusion} presents our conclusions.

\section{The Ghosh-Kumar rotating magnetically charged black hole}
\label{sec:metric}

\subsection{Metric and basic structure}
\label{subsec:metric}

In Boyer-Lindquist coordinates $(t,r,\theta,\phi)$, the metric of the
Ghosh-Kumar rotating magnetically charged black hole reads
\begin{equation}
ds^{2} = -\left(1-\frac{2Mr^{2}}{\Sigma\sqrt{r^{2}+q^{2}}}\right)dt^{2}
        + \frac{\Sigma}{\Delta}\,dr^{2}
        + \Sigma\,d\theta^{2}
        - \frac{2aMr^{2}}{\Sigma\sqrt{r^{2}+q^{2}}}\sin^{2}\theta\,dt\,d\phi
        + \frac{A(r,\theta)}{\Sigma}\sin^{2}\theta\,d\phi^{2},
\label{eq:metric}
\end{equation}
with
\begin{equation}
\Sigma = r^{2}+a^{2}\cos^{2}\theta ,\qquad
\Delta = r^{2}+a^{2}-\frac{2Mr^{2}}{\sqrt{r^{2}+q^{2}}} ,\qquad
A(r,\theta) = (r^{2}+a^{2})^{2}-a^{2}\Delta\sin^{2}\theta .
\label{eq:aux}
\end{equation}

Here $M$ is the mass, $a$ the spin parameter and $q$ the magnetic charge. The
metric reduces to Kerr for $q\to0$ and to Schwarzschild for $a=q=0$. The horizon
positions follow from $\Delta=0$, an equation with in general two positive roots,
the larger corresponding to the event horizon and the smaller to the inner
horizon. The ergosphere boundary is fixed by $g_{tt}=0$, which on the equatorial
plane gives
\begin{equation}
r_{E} = \sqrt{4M^{2}-q^{2}} .
\label{eq:ergo}
\end{equation}

This boundary depends only on the magnetic charge $q$ and is independent of the
spin $a$. We next consider particle motion on the equatorial plane
($\theta=\pi/2$) and set $M=1$. The Hamilton-Jacobi method yields the
first-order geodesic equations~\cite{Yang2025}
\begin{align}
\Sigma\frac{dt}{d\tau} &= a\left(L-aE\sin^{2}\theta\right)
   +\frac{r^{2}+a^{2}}{\Delta}\left[E(r^{2}+a^{2})-aL\right],\\
\Sigma\frac{dr}{d\tau} &= \pm\sqrt{R(r)},\\
\Sigma\frac{d\theta}{d\tau} &= \pm\sqrt{\Theta(\theta)},\\
\Sigma\frac{d\phi}{d\tau} &= \frac{L}{\sin^{2}\theta}-aE
   +\frac{a}{\Delta}\left[E(r^{2}+a^{2})-aL\right],
\end{align}
where the radial and angular effective potentials are
\begin{equation}
R(r)=\left[E(r^{2}+a^{2})-aL\right]^{2}-\Delta\left[K+\varepsilon r^{2}\right],
\end{equation}
\begin{equation}
\Theta(\theta)=Q-\cos^{2}\theta\left[a^{2}(\varepsilon-E^{2})
   +\frac{L^{2}}{\sin^{2}\theta}\right].
\end{equation}

\subsection{Geodesic motion on the equatorial plane}
\label{subsec:geodesic}

Here $\lambda$ denotes the Mino time~\cite{Mino2003}, related to the proper time
$\tau$ by $d\tau/d\lambda=\Sigma$. $K$ is the Carter constant~\cite{Carter1968},
given by $K=(aE-L)^{2}$, while $E$ and $L$ are the energy and angular momentum of
the particle. The parameter $\varepsilon$ distinguishes photons
($\varepsilon=0$) from massive particles ($\varepsilon=1$). For circular orbits
on the equatorial plane the radius ranges from infinity down to the photon
sphere, the latter being determined by

\begin{equation}
R(r)=0 ,\qquad R'(r)=0 .
\end{equation}

\begin{figure}[H]
\centering
\begin{subfigure}{0.32\linewidth}
  \centering
  \includegraphics[width=\linewidth]{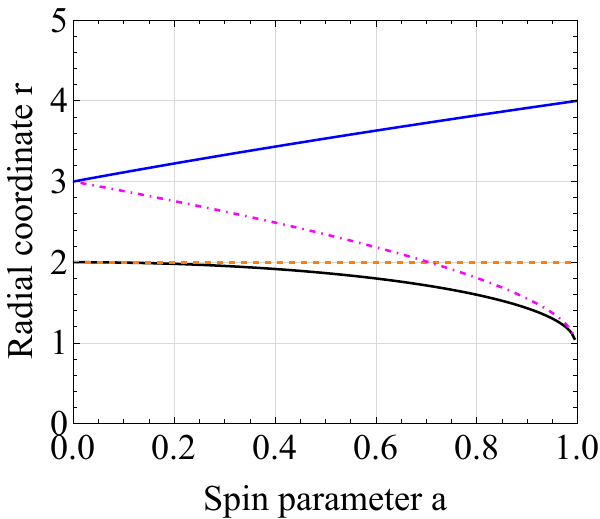}
  \caption{$q=0.1$}
\end{subfigure}\hfill
\begin{subfigure}{0.32\linewidth}
  \centering
  \includegraphics[width=\linewidth]{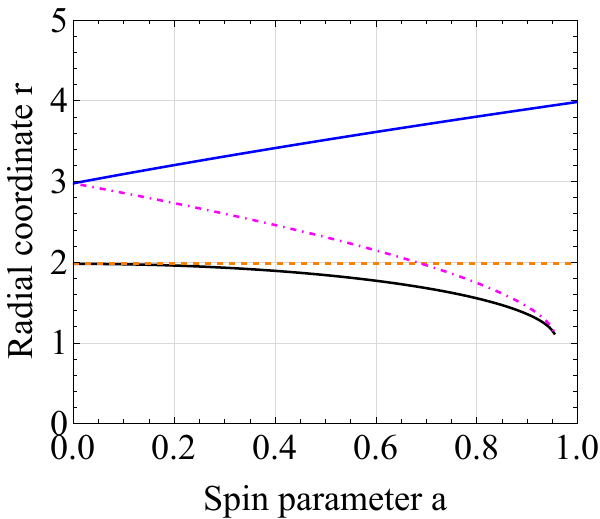}
  \caption{$q=0.3$}
\end{subfigure}\hfill
\begin{subfigure}{0.32\linewidth}
  \centering
  \includegraphics[width=\linewidth]{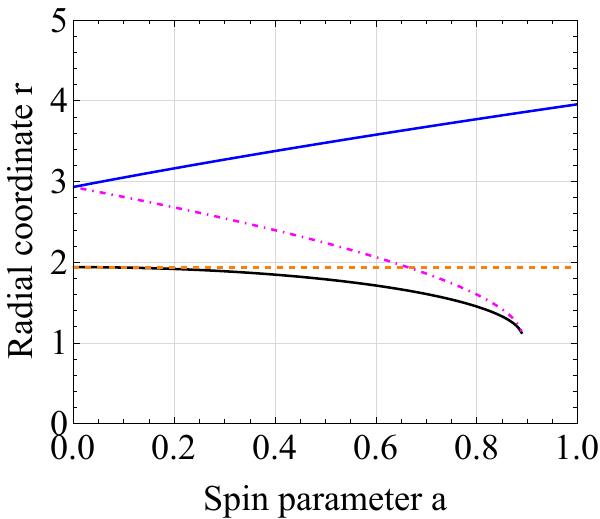}
  \caption{$q=0.5$}
\end{subfigure}
\caption{(color online) Event horizon (black solid), ergosphere boundary (orange dashed),
prograde photon sphere (purple dashed) and retrograde photon sphere (blue solid)
of the GK black hole as functions of the spin $a$.}
\label{fig:1}
\end{figure}

The photon-sphere condition generally yields two radii: one for the prograde
orbit, corotating with the black hole, and one for the retrograde orbit,
counter-rotating. Figure~\ref{fig:1} shows the photon-sphere radii, the
ergosphere boundary and the event horizon radius of the GK black hole as
functions of the spin $a$. The four curves are the event horizon (black solid),
the ergosphere boundary (orange dashed), the prograde photon sphere (purple
dashed) and the retrograde photon sphere (blue solid). As $a$ increases the
event-horizon radius decreases and eventually approaches $r_{+}=1$; the prograde
photon-sphere radius also decreases, whereas the retrograde one grows slowly. A
notable feature is that the ergosphere boundary is a horizontal line, entirely
independent of $a$. This is a characteristic of the GK black hole: even at very
low spin, the ergosphere survives as long as the magnetic charge $q$ is
non-zero.

Figure~\ref{fig:1} also shows that, as the magnetic charge $q$ increases, the
maximum allowed spin decreases appreciably (the tip of the curve moves to the
left). This is crucial for achieving energy extraction at relatively low spin.

A further geometric property is worth emphasizing. Unlike conventional rotating
black holes, whose ergosphere deforms with rotation, the GK ergosphere is
governed by the magnetic charge $q$ and is completely insensitive to the spin
$a$. The magnetic charge thus frees the ergosphere from its absolute dependence
on rotation: even for a static hole ($a=0$), the ergosphere does not vanish as
long as $q\neq0$, which opens the possibility of extracting energy at low and
even vanishing spin.

A circular orbit is characterized by purely azimuthal motion. From the
definition of angular velocity, $\Omega=\dfrac{d\phi/d\tau}{dt/d\tau}$, the
Keplerian angular velocity of a particle on a prograde orbit follows
from~\cite{Bardeen1972}
\begin{equation}
\Omega=\frac{-\partial_{r}g_{t\phi}
+\sqrt{\left(\partial_{r}g_{t\phi}\right)^{2}
-\left(\partial_{r}g_{tt}\right)\left(\partial_{r}g_{\phi\phi}\right)}}
{\partial_{r}g_{\phi\phi}} .
\end{equation}
The expression contains no radial-velocity term, which confirms that in the
circular-orbit approximation the particle has no radial drift and its motion is
strictly confined to the azimuthal direction; this is precisely what
distinguishes circular from plunging motion.

\section{Energy extraction in the circular-orbit region}
\label{sec:circular}

\subsection{Magnetic reconnection process for circular plasma}
\label{subsec:reconnection}

To assess the local energy of the plasma near the black hole it is inconvenient
to use the global variables of the coordinate frame directly. We therefore work in the ZAMO frame~\cite{Bardeen1972}. In
this local frame the metric can be cast into a Minkowski form,
\begin{equation}
ds^{2} = -d\hat{t}^{2} + \sum_{i=1}^{3}\left(d\hat{x}^{i}\right)^{2}
        = \eta_{\mu\nu}\,d\hat{x}^{\mu}d\hat{x}^{\nu}.
\end{equation}

The differential transformation between the ZAMO frame and the global Boyer-Lindquist
coordinates is
\begin{equation}
d\hat{t} = \alpha\,dt ,\qquad
d\hat{x}^{i} = \sqrt{g_{ii}}\,dx^{i} - \alpha\beta^{i}\,dt .
\end{equation}

Two key geometric quantities are defined here: $\alpha$ is the time-dilation
factor induced by gravitational redshift, and $\omega^{\phi}$ describes the
angular velocity of frame dragging. Combining the two yields the shift vector
component $\beta^{\phi}$ of the ZAMO frame,
\begin{equation}
\alpha = \left(-g_{tt}+\frac{g_{\phi t}^{2}}{g_{\phi\phi}}\right)^{1/2},
\quad
\beta^{\phi} = \frac{\sqrt{g_{\phi\phi}}\,\omega^{\phi}}{\alpha},
\quad
\beta^{r} = \beta^{\theta} = 0,
\quad
\omega^{\phi} = -\frac{g_{\phi t}}{g_{\phi\phi}} .
\end{equation}

With these quantities, the local physical (Keplerian) velocity of plasma on a
prograde orbit follows from the global angular velocity $\Omega$,
\begin{equation}
\hat{v}_{K} = \frac{1}{\alpha}\left[\sqrt{g_{\phi\phi}}\,\Omega
            - \alpha\beta^{\phi}\right].
\end{equation}

To describe magnetic reconnection we adopt a single-fluid plasma
approximation. The total energy-momentum tensor $T^{\mu\nu}$ then consists of a
fluid part and an electromagnetic part,
\begin{equation}
T^{\mu\nu} = p\,g^{\mu\nu} + w\,u^{\mu}u^{\nu}
           + F^{\mu}_{\ \ \sigma}F^{\nu\sigma}
           - \frac{1}{4}g^{\mu\nu}F^{\alpha\beta}F_{\alpha\beta}.
\end{equation}

In this expression $p$ and $w$ are the proper pressure and the enthalpy density
of the plasma, $u^{\mu}$ is the fluid four-velocity and $F^{\mu\nu}$ the
electromagnetic field tensor. Since magnetic reconnection is an extremely
efficient release of energy, the magnetic energy is almost entirely converted
into particle kinetic energy. With this physical picture we can safely discard
the contribution of the field tensor. Combining the adiabatic and
incompressible conditions satisfied by the plasma, the framework of Comisso and
Asenjo~\cite{Comisso2021} gives the energy per unit enthalpy at infinity for the
accelerated ($+$) and decelerated ($-$) plasma as
\begin{equation}
e^{\infty}_{\pm} = \frac{-\alpha\,g_{\mu 0}T^{\mu 0}}{w}
= \alpha\hat{\gamma}_{K}\left[(1+\beta^{\phi}\hat{v}_{K})(1+\sigma)^{1/2}
\pm\cos\xi\left(\beta^{\phi}+\hat{v}_{K}\right)\sigma^{1/2}
-\frac{1}{4\hat{\gamma}_{K}^{2}}\frac{(1+\sigma)^{1/2}
+\cos\xi\,\hat{v}_{K}\,\sigma^{1/2}}{1+\sigma-\cos^{2}\xi\,\hat{v}_{K}^{2}\sigma}\right].
\end{equation}

Here $\xi$ is the orientation angle of the fluid in its local rest frame and
$\sigma$ the magnetization parameter, defined as the ratio of the upstream
magnetic energy density to the enthalpy density, $\sigma=B_{0}^{2}/w$.
$\sigma\gg1$ corresponds to a magnetically dominated plasma and $\sigma\ll1$ to a
matter-dominated one; the range $\sigma=3$--$100$ adopted here lies in the
magnetically dominated regime. Because the plasma attains very high orbital
velocities in a strong gravitational field, the corresponding Lorentz factor
$\hat{\gamma}_{K}$ must be included; it is related to the local Keplerian
velocity by
\begin{equation}
\hat{\gamma}_{K} = \left(1-\hat{v}_{K}^{2}\right)^{-1/2}.
\end{equation}

By analogy with the classical Penrose process~\cite{Penrose1969}, energy
extraction via magnetic reconnection requires two conditions to hold
simultaneously: (i) the decelerated plasma that eventually falls into the horizon
must have negative energy at infinity, $e^{\infty}_{-}<0$; (ii) the accelerated
plasma that escapes to infinity must have positive energy, $e^{\infty}_{+}>0$.
Combining the two, the criterion for successful extraction can be written as
\begin{equation}
e^{\infty}_{-}<0 ,\qquad
\Delta e^{\infty}_{+} = e^{\infty}_{+}-\left[1-\frac{\Gamma}{4(\Gamma-1)}\right]>0 ,
\end{equation}
where $\Gamma$ is the polytropic index of the plasma, taken as $4/3$.

\begin{figure}[H]
\centering
\includegraphics[width=0.8\linewidth]{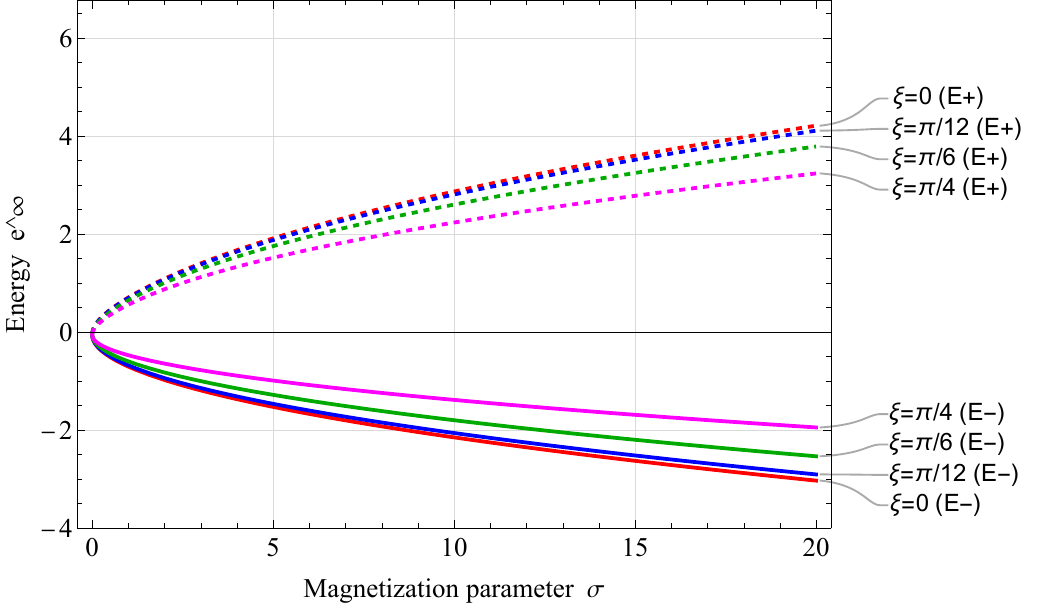}
\caption{(color online) $e^{\infty}_{+}$ (dashed) and $e^{\infty}_{-}$ (solid) as functions of
the magnetization parameter $\sigma$ for different orientation angles $\xi$,
with $a=0.98$, $q=0.01$ and $r=1.2$.}
\label{fig:2}
\end{figure}

To display the energy distribution in the reconnection process and to compare
with existing benchmarks for near-extremal black holes, Fig.~\ref{fig:2} shows
the energy per unit enthalpy $e^{\infty}_{+}$ and $e^{\infty}_{-}$ as functions
of the magnetization parameter $\sigma$. The calculation adopts a near-extremal
spin $a=0.98$, a weak magnetic charge $q=0.01$, and fixes the dominant
reconnection location at $r=1.2$, the X-point defined in Ref.~\cite{Comisso2021},
which lies inside the ergosphere.

As Fig.~\ref{fig:2} shows, $e^{\infty}_{+}$ (dashed), which represents the
accelerated escaping particles, always stays above zero, whereas
$e^{\infty}_{-}$ (solid), which represents the particles falling into the hole,
decreases monotonically with increasing $\sigma$. The decisive indicator of
successful extraction is therefore whether $e^{\infty}_{-}$ can become negative.
Comparing curves of different colours, one sees that as the orientation angle
$\xi$ decreases (the reconnection outflow becomes more toroidal),
$e^{\infty}_{-}$ more readily crosses zero. A smaller $\xi$ thus favours the
production of negative-energy particles and enhances the extraction efficiency,
in agreement with the general expectation for relativistic magnetic
reconnection.

\begin{figure}[H]
\centering
\includegraphics[width=0.8\linewidth]{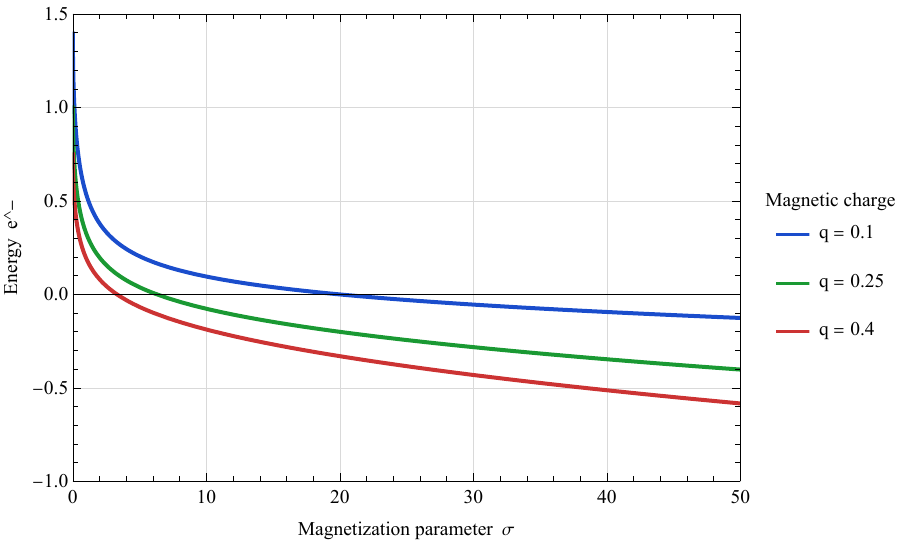}
\caption{(color online) Negative energy $e^{\infty}_{-}$ as a function of the magnetization
parameter $\sigma$ for different magnetic charges, with $a=0.9$, $r=1.6$ and
$\xi=\pi/12$. The three curves correspond to $q=0.1$, $0.25$ and $0.4$, ordered
from top to bottom.}
\label{fig:3}
\end{figure}

Having verified the reliability of the code in the weak-charge limit
(Fig.~\ref{fig:2}), we now ask what the magnetic charge $q$ actually does to the
extraction. For this purpose, Fig.~\ref{fig:3} lowers the spin to $a=0.9$, fixes
the orientation angle at $\xi=\pi/12$, and places the dominant reconnection
location at $r=1.6$, outside the photon sphere: there the prograde photon-sphere
radius is $r_{\mathrm{ph}}\approx1.55$ and the ergosphere boundary
$r_{E}\approx2.00$, so that $r=1.6$ lies inside the ergosphere while still
admitting circular orbits. On this basis we plot the negative energy
$e^{\infty}_{-}$ as a function of $\sigma$ for $q=0.1$, $0.25$ and $0.4$.

As shown in Fig.~\ref{fig:3}, all three curves start from positive values,
decrease monotonically with $\sigma$ and cross zero in turn. The informative
quantity is where the crossing occurs: $q=0.1$ requires $\sigma\approx20$ for
$e^{\infty}_{-}$ to become negative, $q=0.25$ brings this forward to
$\sigma\approx6.3$, and $q=0.4$ needs only $\sigma\approx3.3$. In other words,
the larger the magnetic charge, the more easily the same reconnection strength
drives the decelerated plasma into a negative-energy state.

This trend stems from the nonlinear dependence of $e^{\infty}_{-}$ on the ZAMO
frame-dragging velocity $\beta^{\phi}$ and the Keplerian velocity
$\hat{v}_{K}$. Taking $a=0.9$ and $r=1.6$ as an example, when the magnetic charge
increases from $0.1$ to $0.4$, $\beta^{\phi}$ drops from $2.67$ to $2.12$ and
$\hat{v}_{K}$ from $0.887$ to $0.681$. Both decrease, but the gap between
$(1+\beta^{\phi}\hat{v}_{K})$ and $\cos\xi\,(\beta^{\phi}+\hat{v}_{K})$ widens
progressively, so that the energy at infinity of the decelerated plasma turns
negative more quickly.

Meanwhile the ergosphere does not disappear. The ergosphere boundary of the GK
black hole,
\begin{equation}
r_{E}=\sqrt{4M^{2}-q^{2}},
\end{equation}
moves inwards only slowly with the magnetic charge: as $q$ grows from $0.1$ to
$0.4$, $r_{E}$ falls merely from $2.00$ to $1.96$~\cite{Ghosh2021}, and the
corresponding photon-sphere radius shifts from $1.53$ to $1.33$; $r=1.6$ remains
outside the photon sphere and inside the ergosphere throughout.

These results show that at a moderate spin such as $a=0.9$, a sufficiently large
magnetic charge makes $e^{\infty}_{-}$ negative already for magnetizations of
order unity, so that extraction no longer relies on near-extremal rotation. The
magnetic charge thus acts as a spin-independent control: it neither removes the
ergosphere nor fails to relax the magnetic-field requirement imposed by the
negative-energy condition.

\subsection{Parameter space for energy extraction}
\label{subsec:params}

In Sec.~\ref{subsec:reconnection} we verified the feasibility of energy
extraction via magnetic reconnection by plotting the energy against the
magnetization parameter $\sigma$. To assess more broadly under which conditions
the black-hole energy can be "mined", we examine the joint constraints on the
spin $a$ and the reconnection location $r$ in a two-dimensional parameter space.

\begin{figure}[H]
\centering
\begin{subfigure}{0.48\linewidth}
  \centering
  \includegraphics[width=\linewidth]{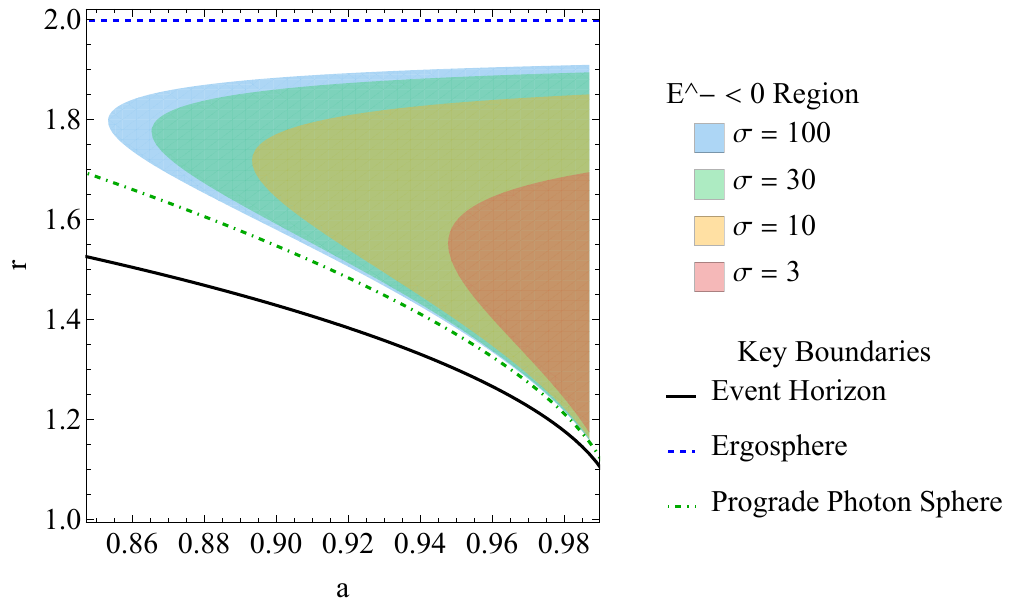}
  \caption{$q=0.1$}
\end{subfigure}\hfill
\begin{subfigure}{0.48\linewidth}
  \centering
  \includegraphics[width=\linewidth]{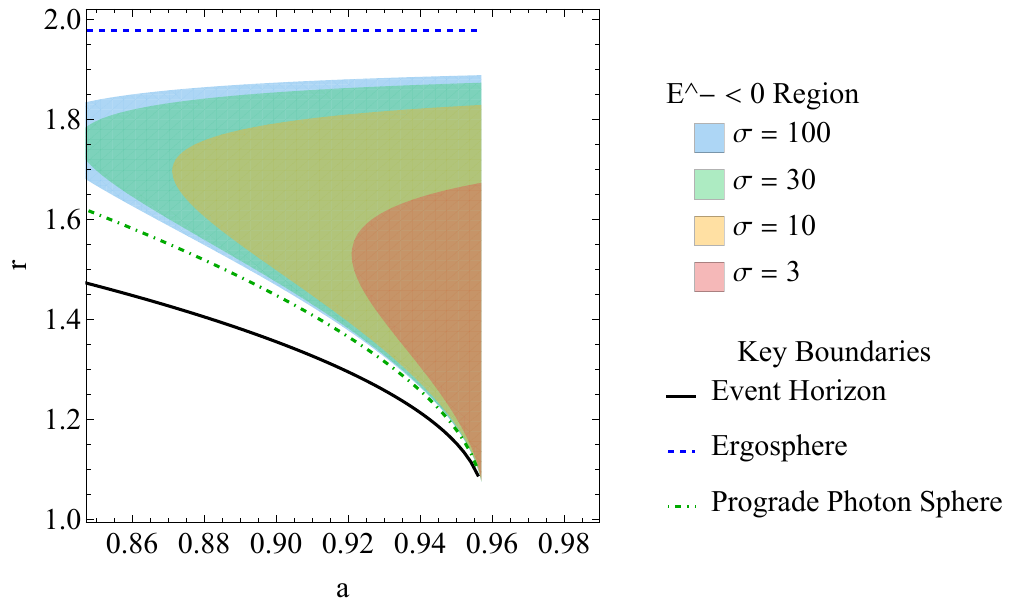}
  \caption{$q=0.3$}
\end{subfigure}
\caption{(color online) Parameter space for energy extraction of the GK black hole in the
$r$--$a$ plane: (a) $q=0.1$; (b) $q=0.3$. The coloured regions denote the
parameter space with $e^{\infty}_{-}<0$, corresponding from inside outwards to
$\sigma=3$, $10$, $30$ and $100$. The black solid, blue dashed and green
dash-dotted lines mark the event horizon, the ergosphere boundary and the
prograde photon sphere, respectively.}
\label{fig:4}
\end{figure}

We perform a grid scan in the $r$--$a$ plane. Figure~\ref{fig:4} shows, for a fixed
orientation angle $\xi=\pi/12$, the effective extraction regions corresponding to
different magnetizations; the values $\sigma=3$, $10$, $30$ and $100$ are
consistent with the typical choices of Ref.~\cite{Comisso2021}. The coloured
regions indicate the parameter space satisfying the central criterion
$e^{\infty}_{-}<0$. The boundaries are set by three lines: the black solid curve
outlines the event horizon, the blue dashed line the ergosphere boundary, and the
green dash-dotted line the prograde photon sphere.

As Fig.~\ref{fig:4} shows, the effective extraction region (coloured) is strictly
confined between the event horizon and the ergosphere boundary. Comparing
Figs.~\ref{fig:4}(a) and (b), two features stand out. First, as the magnetization
increases (from the inner to the outer region), the area grows markedly: for
$\sigma=3$ only a small patch survives at high spin, whereas for $\sigma=100$ the
region almost fills the whole area above the horizon. A stronger magnetic field
thus produces negative-energy particles more efficiently and makes the extraction
condition easier to satisfy. Second, and most importantly, the magnetic charge
$q$ widens the extraction space at low spin. The blue dashed line (ergosphere
boundary) remains horizontal and does not change with $a$, confirming the earlier
conclusion that the ergosphere is fixed by the magnetic charge alone. As $q$
increases from $0.1$ to $0.3$, the left edge of the coloured region, i.e. the
minimum spin permitting extraction, moves from $a\approx0.85$ to $a\approx0.83$;
at the same time the ergosphere boundary shifts inwards by about $0.02$ and the
upper edge of the coloured region lowers slightly.

The right ends of the two panels differ. For $q=0.1$ the horizon extends all the
way to $a\approx0.99$ and the parameter space remains continuous across the
figure, whereas for $q=0.3$ the maximum allowed spin is only $a\approx0.958$;
beyond this value the horizon disappears, the spacetime degenerates into a naked
singularity and the coloured region terminates. This difference indicates that,
while relaxing the negative-energy condition, the magnetic charge also lowers the
highest spin the hole can sustain, and the two effects together push the
extraction window towards low spin.

\begin{figure}[H]
\centering
\begin{subfigure}{0.32\linewidth}
  \centering
  \includegraphics[width=\linewidth]{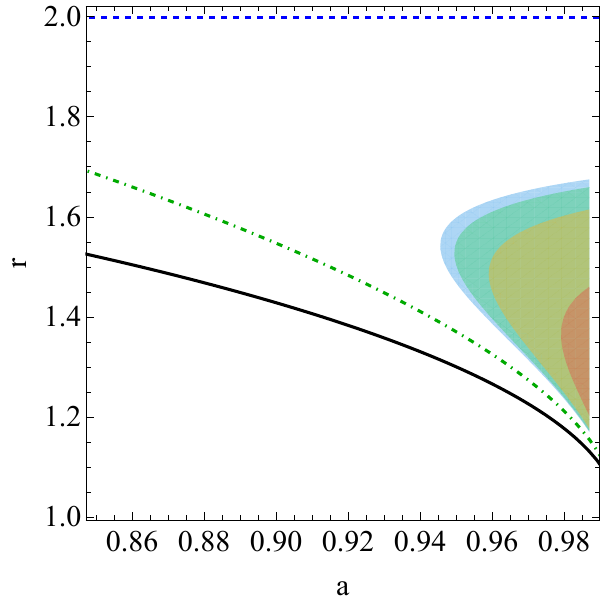}
  \caption{$\xi=\pi/6$}
\end{subfigure}\hfill
\begin{subfigure}{0.32\linewidth}
  \centering
  \includegraphics[width=\linewidth]{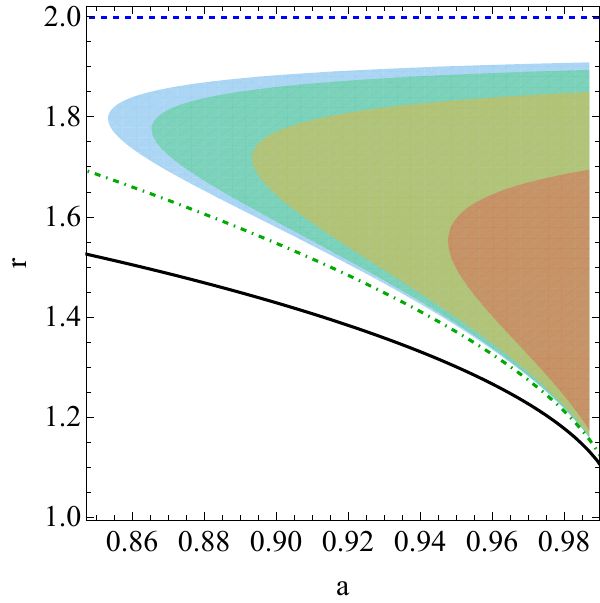}
  \caption{$\xi=\pi/12$}
\end{subfigure}\hfill
\begin{subfigure}{0.32\linewidth}
  \centering
  \includegraphics[width=\linewidth]{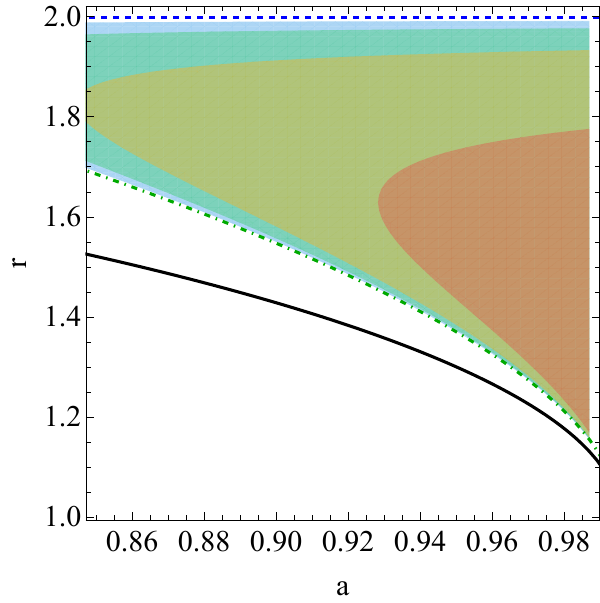}
  \caption{$\xi=0$}
\end{subfigure}
\caption{(color online) Parameter space for energy extraction at different orientation angles,
with $q=0.1$: (a) $\xi=\pi/6$; (b) $\xi=\pi/12$; (c) $\xi=0$. The coloured
regions correspond from inside outwards to $\sigma=3$, $10$, $30$ and $100$; the
black solid, blue dashed and green dash-dotted lines mark the event horizon, the
ergosphere boundary and the prograde photon sphere.}
\label{fig:5}
\end{figure}

In the first half of this subsection the orientation angle was held fixed while
the influence of the magnetic charge was examined. In fact, the orientation of
the reconnection outflow relative to the toroidal direction in the local rest
frame also changes the ease of extraction: the smaller $\xi$, the closer the
outflow direction to the rotation direction of the hole. To quantify this, we fix
$q=0.1$ in Fig.~\ref{fig:5} and take $\xi=\pi/6$, $\pi/12$ and $0$, keeping the
other parameters as in Fig.~\ref{fig:4}.

As Fig.~\ref{fig:5} shows, the orientation angle strongly affects the effective
extraction region. For $\xi=\pi/6$ the coloured region appears only at high spin,
$a\gtrsim0.945$, and is compressed vertically into the narrow range
$r\approx1.25$--$1.67$. When $\xi$ decreases to $\pi/12$ the left edge moves down
to $a\approx0.85$ and the vertical extent grows to $r\approx1.88$. For $\xi=0$
the coloured region extends all the way to $a<0.80$ and its upper edge reaches
the ergosphere boundary ($r\approx1.99$).

This trend is consistent with the conclusion drawn from Fig.~\ref{fig:2}. The
smaller $\xi$, the more toroidal the reconnection outflow, the more easily the
energy at infinity $e^{\infty}_{-}$ of the decelerated plasma becomes negative,
so that the extraction condition is satisfied over a wider spin range and at
larger reconnection radii. Physically, a toroidal outflow removes angular
momentum from the hole most effectively, which suggests that in a realistic
magnetospheric environment, where reconnection occurs predominantly in the
toroidal direction, even a slowly rotating black hole can release energy
efficiently.

\subsection{Power and efficiency}
\label{subsec:power}

Having confirmed that extraction is feasible, the next question is how much power
it can provide. The power extracted through magnetic reconnection per unit time
is~\cite{Comisso2021}
\begin{equation}
P=-e^{\infty}_{-}\,wA_{in}U_{in},
\end{equation}
where $w$ is the enthalpy density of the plasma and $U_{in}$ the dimensionless
inflow velocity in the ZAMO frame. For a collisionless magnetized plasma the
inflow velocity is $U_{in}\approx0.1$~\cite{Comisso2021,Comisso2016}: the steady
reconnection rate in a collisionless plasma is about $0.1\,v_{A}$ and is
independent of the system size and microscopic details~\cite{Comisso2016}, which
makes this value fairly universal. The present discussion remains in this regime.
$A_{in}$ is the effective cross-sectional area occupied by the inflow plasma
inside the ergosphere, which between the photon sphere and the ergosphere
boundary is approximated by~\cite{Comisso2021}
\begin{equation}
A_{in}\sim r_{E}^{2}-r_{\mathrm{ph}}^{2},
\end{equation}
where $r_{E}$ is the ergosphere boundary and $r_{\mathrm{ph}}$ the prograde
photon-sphere radius. For $a=0.95$: when $q=0.1$,
$r_{\mathrm{ph}}\approx1.37$ and $r_{E}\approx2.00$, hence $A_{in}\approx2.11$;
when $q=0.3$, $r_{\mathrm{ph}}\approx1.18$ and $r_{E}$ hardly changes, hence
$A_{in}\approx2.52$. A larger magnetic charge moves the photon sphere inwards
appreciably while leaving the ergosphere boundary essentially fixed, so the
effective cross-section grows.

\begin{figure}[H]
\centering
\includegraphics[width=0.8\linewidth]{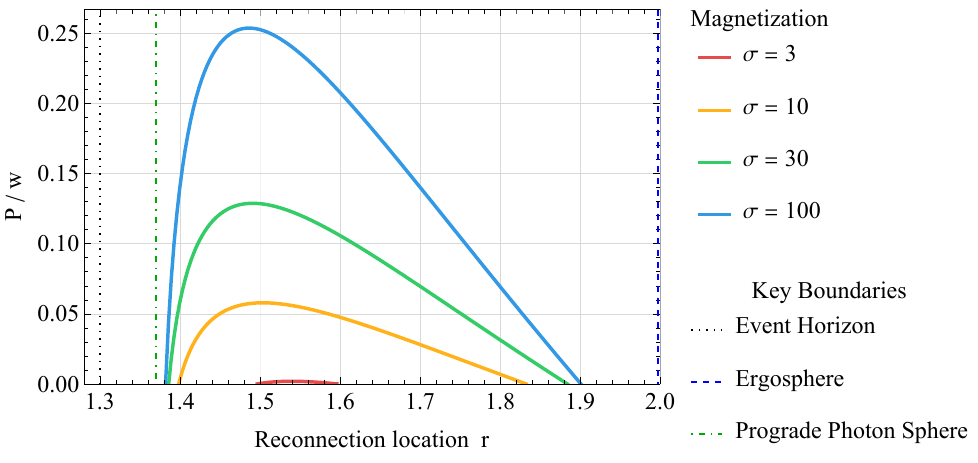}
\caption{(color online) Power per unit enthalpy $P/w$ as a function of the reconnection
location $r$ for $q=0.1$ and $a=0.95$. The four curves correspond to $\sigma=3$,
$10$, $30$ and $100$; the vertical dotted, dashed and dash-dotted lines mark the
event horizon, the ergosphere boundary and the prograde photon sphere.
For $\sigma=3$ the power stays below $10^{-3}$ and the curve almost coincides
with the horizontal axis.}
\label{fig:6}
\end{figure}

Figure~\ref{fig:6} gives the power per unit enthalpy $P/w$ as a function of the
reconnection location $r$ for $q=0.1$ and $a=0.95$.

As Fig.~\ref{fig:6} shows, all four curves rise from zero, pass a peak and return
to zero, the effective interval lying outside the photon sphere and inside the
ergosphere boundary. The peak increases monotonically with $\sigma$: below
$10^{-3}$ for $\sigma=3$ and up to $0.254$ for $\sigma=100$, a difference of more
than two orders of magnitude. The peak positions nearly coincide
($r\approx1.47$--$1.48$), indicating that the magnetization sets the magnitude of
the power but does not shift the most favourable reconnection location.

\begin{figure}[H]
\centering
\includegraphics[width=0.8\linewidth]{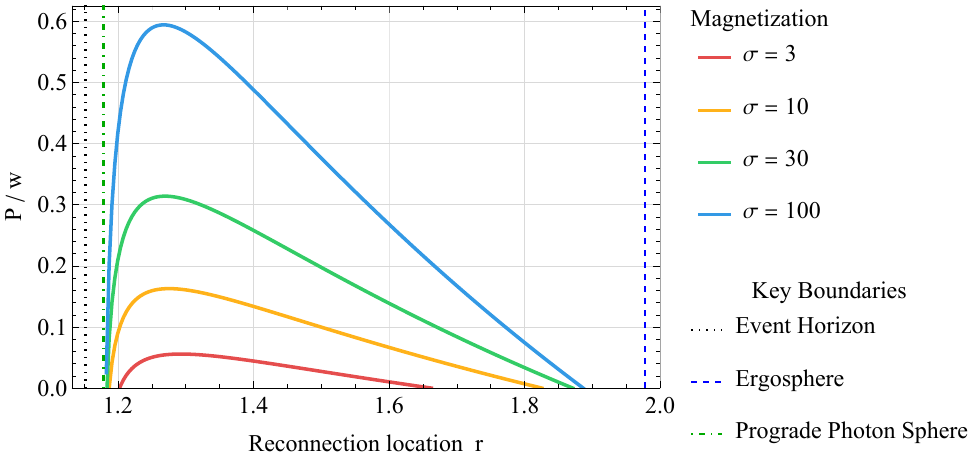}
\caption{(color online) Power per unit enthalpy $P/w$ as a function of the reconnection
location $r$ for $q=0.3$ and $a=0.95$. The four curves correspond to $\sigma=3$,
$10$, $30$ and $100$; the vertical dotted, dashed and dash-dotted lines mark the
event horizon, the ergosphere boundary and the prograde photon sphere. Here
$r_{+}\approx1.15$ and $r_{\mathrm{ph}}\approx1.18$, which are very close,
indicating that this configuration is close to the maximum spin allowed for
$q=0.3$ ($a_{\max}\approx0.958$).}
\label{fig:7}
\end{figure}

We now raise the magnetic charge to $q=0.3$ while keeping the other parameters
unchanged. Then $r_{\mathrm{ph}}\approx1.18$ and $r_{E}\approx1.98$, giving
$A_{in}\approx2.52$, about $20\%$ larger than for $q=0.1$.
Figure~\ref{fig:7} shows the corresponding $P/w$.

As Fig.~\ref{fig:7} shows, the four curves are similar in shape to those of
Fig.~\ref{fig:6} but are shifted inwards and markedly higher. The peaks are
$0.055$ ($\sigma=3$), $0.160$ ($\sigma=10$), $0.311$ ($\sigma=30$) and $0.594$
($\sigma=100$), all located near $r\approx1.27$.

Two points emerge from the comparison with Fig.~\ref{fig:6}. First, at the same
spin the larger magnetic charge raises the peak power from $0.254$ to $0.594$, a
factor of about $2.3$; this comes both from the larger effective cross-section
($2.11\to2.52$) and from stronger frame dragging near the horizon. Second, the
peak position moves inwards from $r\approx1.48$ to $r\approx1.27$, because the
magnetic charge contracts the horizon and the photon sphere simultaneously. The
magnetic charge thus not only raises the magnitude of the extractable power but
also moves the extraction closer to the hole.

Power measures the total amount extracted; whether the mechanism is worthwhile is
judged by a second indicator. Following the definition of Ref.~\cite{Comisso2021},
the efficiency is the ratio of the energy per unit enthalpy of the escaping
plasma to that of the swallowed plasma,
\begin{equation}
\eta=\frac{e^{\infty}_{+}}{e^{\infty}_{+}+e^{\infty}_{-}} .
\end{equation}

\begin{figure}[H]
\centering
\includegraphics[width=0.8\linewidth]{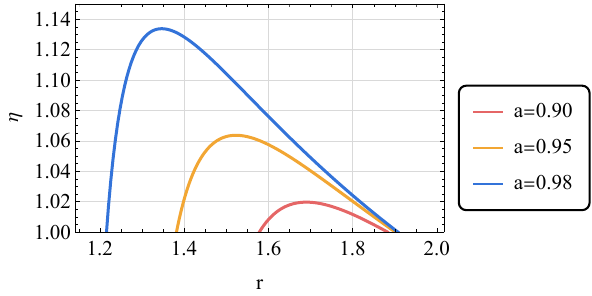}
\caption{(color online) Energy extraction efficiency $\eta$ as a function of the reconnection
location $r$ for $q=0.1$ and $\sigma=100$. The three curves correspond to
$a=0.90$, $0.95$ and $0.98$.}
\label{fig:8}
\end{figure}

\begin{figure}[H]
\centering
\includegraphics[width=0.8\linewidth]{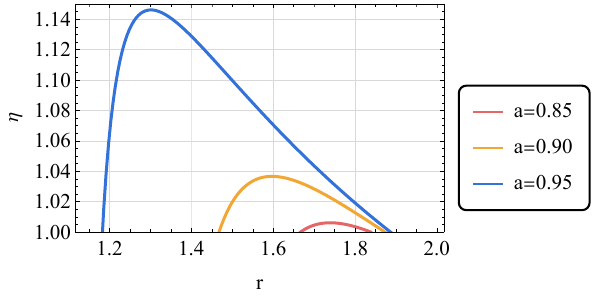}
\caption{(color online) Energy extraction efficiency $\eta$ as a function of the reconnection
location $r$ for $q=0.3$ and $\sigma=100$. The three curves correspond to
$a=0.85$, $0.90$ and $0.95$.}
\label{fig:9}
\end{figure}

Since the swallowed branch has $e^{\infty}_{-}<0$ in the extraction region, the
denominator is smaller than the numerator and $\eta$ necessarily exceeds unity;
once $e^{\infty}_{-}$ turns positive, $\eta$ falls back below unity. The
deviation of $\eta$ from unity therefore measures the net gain directly, a value
closer to unity indicating marginal extraction. In what follows we fix
$\sigma=100$ and $\xi=\pi/12$ and examine the influence of the spin on the
efficiency. Note that the maximum allowed spin differs between magnetic charges,
so Figs.~\ref{fig:8} and~\ref{fig:9} each adopt a set of spin values close to the
respective extremal limit.

As Fig.~\ref{fig:8} shows, all three curves form a peak of finite width above
$\eta=1$ and fall rapidly back to unity outside it. As the spin increases from
$0.90$ to $0.98$ the peak rises from $1.020$ to $1.133$ and its position moves
inwards from $r\approx1.69$ to $r\approx1.35$. Notably, even at the relatively
low spin $a=0.90$ the efficiency exceeds unity, but only by about $2\%$,
indicating that extraction, although it occurs, yields a very limited net gain.

As Fig.~\ref{fig:9} shows, the curves are similar in shape to those of
Fig.~\ref{fig:8} but shift inwards and rise appreciably with the larger magnetic
charge. The peaks are $1.006$ ($a=0.85$), $1.037$ ($a=0.90$) and $1.146$
($a=0.95$), located at $r\approx1.74$, $1.60$ and $1.30$, respectively. For
$a=0.85$ the peak exceeds unity by only six parts in a thousand, so the curve
almost coincides with $\eta=1$.

Comparing the two figures also reveals the effect of the magnetic charge on the
efficiency: at $a=0.90$ the peak for $q=0.3$ ($1.037$) is higher than for $q=0.1$
($1.020$), and at $a=0.95$ the peak rises from $1.064$ to $1.146$. At a fixed
spin, therefore, the larger the magnetic charge, the higher the extraction
efficiency, and this improvement is more pronounced at higher spin.

Magnetic reconnection is not the only route to draining a rotating black hole.
The BZ process, supported by the magnetic flux threading the horizon, also relies
on frame dragging, but the two differ substantially in magnitude and in their
parameter dependence~\cite{Blandford1977}.

Dividing the power obtained above by the BZ power,
\begin{equation}
P_{BZ}=\frac{\kappa}{16\pi}\Phi_{H}^{2}
\left(\Omega_{H}^{2}+c_{1}\Omega_{H}^{4}+c_{2}\Omega_{H}^{6}\right),
\end{equation}
and inserting the horizon quantities of the GK black hole,
\begin{equation}
\Phi_{H}=2\pi\left(r_{+}^{2}+a^{2}\right)B_{0}\sin\xi ,
\qquad
\Omega_{H}=-\frac{g_{\phi t}}{g_{\phi\phi}}\bigg|_{r=r_{+}}
=\frac{a}{r_{+}^{2}+a^{2}},
\end{equation}
one obtains
\begin{equation}
\frac{P}{P_{BZ}}
=\frac{-4e^{\infty}_{-}A_{in}U_{in}}
{\kappa\pi\sigma\left(\Omega_{H}^{2}+c_{1}\Omega_{H}^{4}
+c_{2}\Omega_{H}^{6}\right)\sin^{2}\xi\left(r_{+}^{2}+a^{2}\right)^{2}} ,
\end{equation}
where $\kappa\approx0.05$, $c_{1}\approx1.38$ and $c_{2}\approx-9.2$ are
numerical coefficients taken from Ref.~\cite{Tchekhovskoy2010}, and
$B_{0}=\sqrt{w\sigma}$ is the upstream magnetic field strength.

This ratio has two testable features. First, it depends strongly on $\xi$: since
the denominator contains $\sin^{2}\xi$, the ratio grows rapidly as $\xi$
decreases, with a leading scaling close to $\sin^{-2}\xi$. This is consistent
with the conclusion of Sec.~\ref{subsec:params} that a smaller $\xi$ favours
extraction. Second, the ratio decreases rapidly as the spin falls, as the
following table shows.

\begin{table}[H]
\centering
\caption{Power ratio of magnetic reconnection to the BZ mechanism for
$\xi=\pi/12$.}
\label{tab:1}
\begin{tabular}{ccccc}
\toprule
$a$ & $q$ & $\sigma$ & $r$ & $P/P_{BZ}$ \\
\midrule
0.98 & 0.01 & 10  & 1.3 & 4.80  \\
0.95 & 0.10 & 100 & 1.5 & 1.04  \\
0.90 & 0.10 & 100 & 1.6 & 0.170 \\
\bottomrule
\end{tabular}
\end{table}

The table shows that, for the conventional value $\xi=\pi/12$, the reconnection
power exceeds the BZ power appreciably only when the spin approaches the
extremal limit; at $a=0.90$ the ratio falls below unity. The advantage of
magnetic reconnection over BZ is therefore not unconditional but is concentrated
in the parameter range of small orientation angle and moderate magnetization.

\section{Energy extraction in the plunging region}
\label{sec:plunging}

\subsection{Magnetic reconnection from the ISCO inwards}
\label{subsec:plunging-reconnection}

A realistic accretion flow does not remain on circular orbits indefinitely. Gas
falls inwards from outside; circular orbits are stable only outside the innermost
stable circular orbit (ISCO). Once the ISCO is crossed, any small perturbation
excites a radial velocity and the plasma plunges inwards. The region extending
from the ISCO down to the horizon is the plunging region~\cite{Chen2024}.

On a circular orbit the four-velocity has only an azimuthal component and a single
Keplerian velocity describes the whole motion. Inside the plunging region the
radial component no longer vanishes and this description breaks down. We retain
the ZAMO frame and simply add the radial component to the four-velocity,
\begin{equation}
\hat{U}^{\mu}=\hat{\gamma}_{s}\left(1,\ \hat{v}_{s}^{(r)},\ 0,\
\hat{v}_{s}^{(\phi)}\right),
\end{equation}
where $\hat{v}_{s}^{(r)}$ and $\hat{v}_{s}^{(\phi)}$ are the local radial and
azimuthal velocities and $\hat{\gamma}_{s}$ the corresponding Lorentz factor.
In Boyer-Lindquist coordinates the three non-vanishing components of the same
four-velocity are
\begin{equation}
\hat{U}^{t}=\frac{E-\omega^{\phi}L}{\alpha},\qquad
\hat{U}^{r}=\sqrt{g_{rr}}\,U^{r},\qquad
\hat{U}^{\phi}=\frac{L}{\sqrt{g_{\phi\phi}}},
\end{equation}
the two sets of components describing the same vector and being mutually
convertible~\cite{Bardeen1972}.

The radial velocity is not independent; it is determined by the radial effective
potential,
\begin{equation}
\left(U^{r}\right)^{2}=\frac{R(r)}{r^{4}} ,
\end{equation}
where $\rho^{2}=r^{2}$ on the equatorial plane and $R(r)$ is the radial effective
potential given in Sec.~\ref{sec:metric}. On the other hand, stationarity and
axisymmetry of the spacetime conserve the energy $E$ and angular momentum $L$
along geodesics. At the ISCO the plasma can still be regarded as moving on a
circular orbit, so the conserved quantities there are taken as the starting point
of the plunging segment,
\begin{equation}
E_{I}=E(r_{I}),\qquad L_{I}=L(r_{I}).
\end{equation}
Substituting back into the radial equation gives an explicit expression for the
radial velocity,
\begin{equation}
U^{r}=-\frac{1}{r^{2}}\sqrt{-\Delta\left[\left(aE_{I}-L_{I}\right)^{2}+r^{2}\right]
+\left[\left(r^{2}+a^{2}\right)E_{I}-aL_{I}\right]^{2}} ,
\end{equation}
the minus sign indicating inward motion.

With all four components at hand, the two local velocities
$\hat{v}_{s}^{(r)}$ and $\hat{v}_{s}^{(\phi)}$ can be written down directly and
inserted into the energy conditions. Compared with the circular case there is an
extra layer of structure: besides being separated in the azimuthal direction, the
accelerated and decelerated plasmas are also separated radially. The energy at
infinity therefore acquires, in addition to the familiar
$(1+\beta^{\phi}\hat{v}_{s}^{(\phi)})$ term, a set of cross terms involving the
radial velocity and the outflow velocity. The outflow velocity depends on the
magnetization,
\begin{equation}
v_{\mathrm{out}}=\sqrt{\frac{\sigma}{1+\sigma}},\qquad
\gamma_{\mathrm{out}}=\sqrt{1+\sigma}.
\end{equation}
Inserting the two local velocities into the general energy expression yields the
energy per unit enthalpy at infinity in the plunging region~\cite{Chen2024}
\begin{equation}
e^{\infty}_{\pm}=\alpha\hat{\gamma}_{s}\gamma_{\mathrm{out}}
\left[\left(1+\beta^{\phi}\hat{v}_{s}^{(\phi)}\right)
\pm v_{\mathrm{out}}\left(\hat{v}_{s}+\beta^{\phi}
\frac{\hat{v}_{s}^{(\phi)}}{\hat{v}_{s}}\right)\cos\xi
\mp v_{\mathrm{out}}\beta^{\phi}
\frac{\hat{v}_{s}^{(r)}}{\hat{\gamma}_{s}\hat{v}_{s}}\sin\xi\right]
-\frac{\alpha\tilde{p}}{\hat{\gamma}_{s}\gamma_{\mathrm{out}}}
\left(1\pm\hat{v}_{s}v_{\mathrm{out}}\cos\xi\right),
\end{equation}
where the local total velocity is defined as
\begin{equation}
\hat{v}_{s}=\sqrt{\left(\hat{v}_{s}^{(r)}\right)^{2}
+\left(\hat{v}_{s}^{(\phi)}\right)^{2}} .
\label{eq:vstot}
\end{equation}
Here $\tilde{p}=p/w$ is the ratio of pressure to enthalpy density, taken as
$1/4$ for a relativistic thermal plasma. The expression holds for any stationary
and axisymmetric spacetime: the entire influence of the geometry is contained in
$\alpha$ and $\beta^{\phi}$~\cite{Chen2024}.

A simple check: setting $\xi=0$ removes the radial term containing $\sin\xi$ and
the expression immediately reduces to the circular-orbit form. This treatment has
previously been applied to the comparison of circular and plunging plasma in the
Kerr-Sen-AdS$_4$ background~\cite{Zeng2025}; here we extend it to the
magnetically charged rotating black hole.

\begin{figure}[H]
\centering
\begin{subfigure}{0.48\linewidth}
  \centering
  \includegraphics[width=\linewidth]{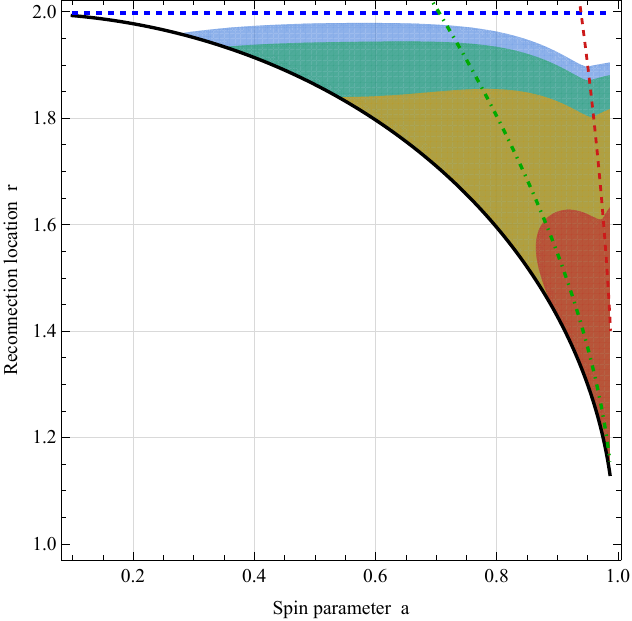}
  \caption{$q=0.1$}
\end{subfigure}\hfill
\begin{subfigure}{0.48\linewidth}
  \centering
  \includegraphics[width=\linewidth]{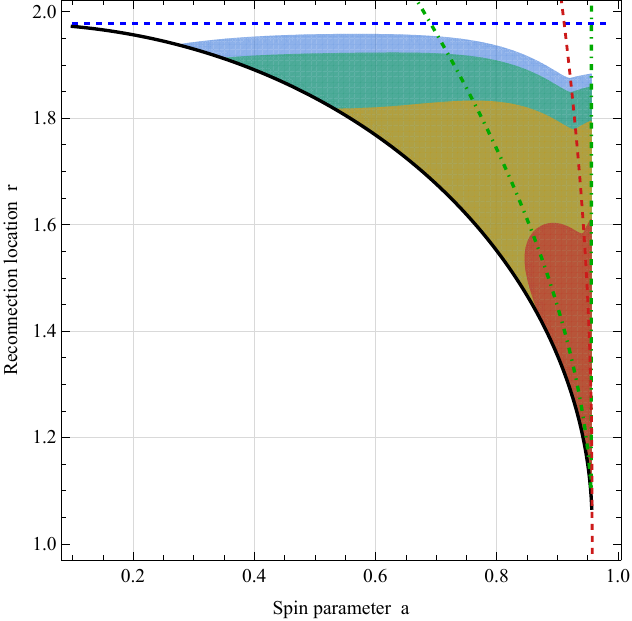}
  \caption{$q=0.3$}
\end{subfigure}
\caption{(color online) Parameter region allowing energy extraction in the plunging region
for $\xi=\pi/12$. The coloured regions correspond from inside outwards to
$\sigma=3$, $10$, $30$ and $100$; the black solid, blue dashed, green
dash-dotted and red dashed lines mark the event horizon, the ergosphere
boundary, the prograde photon sphere and the ISCO. For $q=0.3$ the maximum spin
is $a_{\max}\approx0.958$; beyond this value the spacetime degenerates into a
naked singularity and the parameter space terminates.}
\label{fig:10}
\end{figure}

Scanning the above energy conditions over the $r$--$a$ plane yields the parameter
region allowing extraction in the plunging region, shown in
Fig.~\ref{fig:10}.

As Fig.~\ref{fig:10} shows, the allowed region of the plunging case extends from
the ISCO down to the horizon and crosses the ergosphere boundary. For
$\sigma=100$ the left edge of the coloured region lies at $a\approx0.29$
($q=0.1$) and $a\approx0.28$ ($q=0.3$); that is, plunging plasma still satisfies
the negative-energy condition at a spin of about $0.3$. For comparison, the
circular case with the same $\sigma=100$ requires $a\gtrsim0.853$, so the
plunging region lowers the threshold by about two thirds. Remarkably, the
magnetic charge has almost no effect on the minimum spin: raising $q$ from
$0.1$ to $0.3$ shifts the left edge only from $0.29$ to $0.28$. Its influence is
felt at the other end of the parameter space: it suppresses the maximum allowed
spin (from $0.995$ to $0.958$) and truncates the region on the right. This is
consistent with the way the magnetic charge acts on the circular parameter space
in Sec.~\ref{subsec:params}: it does not broaden the low-spin side but narrows
the high-spin side. In addition, the allowed region shrinks rapidly as $\sigma$
decreases: for $\sigma=30$ the left edge retreats to $a\approx0.37$, for
$\sigma=10$ to $0.56$, and for $\sigma=3$ to $0.87$. The low-spin advantage of
the plunging region therefore requires a sufficient magnetization and essentially
disappears in the weakly magnetized case. Moreover, the part of Fig.~\ref{fig:10}
outside the ISCO is obtained from the circular-orbit formulas and agrees with
Fig.~\ref{fig:4}, which provides an independent check that the plunging energy
conditions are implemented correctly. It should be noted that the above criterion
takes $e^{\infty}_{-}<0$ as sufficient and does not follow the ultimate fate of
the accelerated plasma. Recent work has pointed out that the accelerated branch
must actually escape the gravitational pull of the hole for extraction to occur,
and that for a Kerr black hole this stronger requirement yields a higher lower
bound on the spin~\cite{YuChih2026}. We retain the conventional negative-energy
criterion, so the thresholds obtained here should be understood as necessary
conditions.

\subsection{Power of the plunging region versus circular orbits}
\label{subsec:plunging-power}

\begin{figure}[H]
\centering
\includegraphics[width=0.8\linewidth]{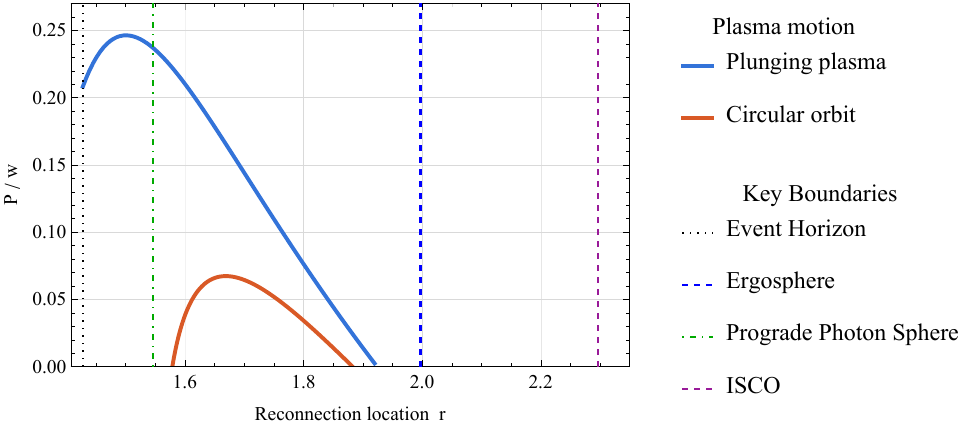}
\caption{(color online) Power per unit enthalpy of the plunging region compared with the
circular-orbit case, for $q=0.1$, $a=0.9$, $\sigma=100$ and $\xi=\pi/12$. The
blue solid curve is the plunging region and the red solid curve the circular
orbit; the latter is drawn for $r<r_{I}$ only for comparison, since circular
orbits are unstable there. The vertical dashed lines mark, from left to right,
the event horizon, the prograde photon sphere, the ergosphere boundary and the
ISCO.}
\label{fig:11}
\end{figure}

Section~\ref{subsec:plunging-reconnection} established in which parameter range
the plunging region permits extraction, but not how much can be extracted. Here
we compare the power and efficiency of the two kinematics. The parameters are
fixed at $q=0.1$, $a=0.9$, $\sigma=100$ and $\xi=\pi/12$; the only difference is
how the plasma moves through the reconnection layer, one branch circling on a
circular orbit and the other plunging inwards from the ISCO. Plotting the two in
a single $r$--$P/w$ diagram gives Fig.~\ref{fig:11}.

As Fig.~\ref{fig:11} shows, the plunging power exceeds the circular one over the
entire extractable interval. The plunging peak occurs at $r\approx1.48$ with a
value of about $0.246$, whereas the circular peak occurs at $r\approx1.66$ with
only about $0.065$. The two differ by nearly a factor of four, and the plunging
peak lies closer to the horizon, precisely where gravitational redshift is
strongest and negative energy is most easily swallowed.

\begin{figure}[H]
\centering
\includegraphics[width=0.8\linewidth]{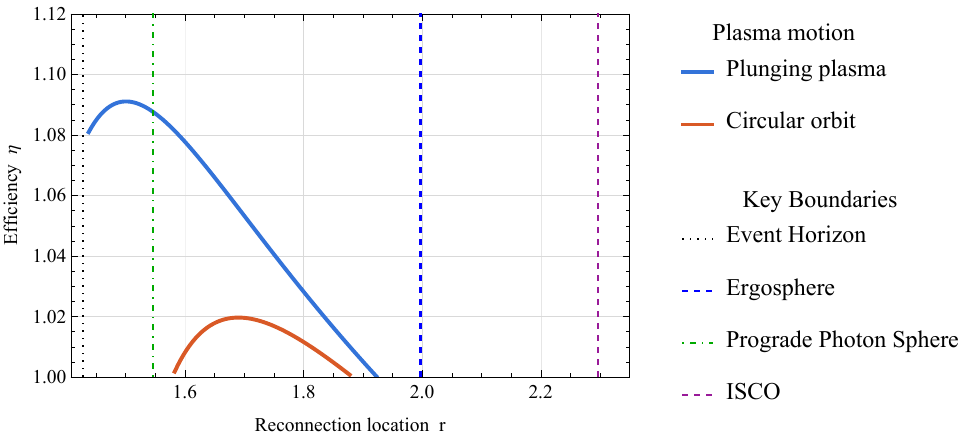}
\caption{(color online) Energy extraction efficiency $\eta$ of the plunging region and of the
circular-orbit case as a function of the reconnection location $r$, with the
parameters of Fig.~\ref{fig:11}.}
\label{fig:12}
\end{figure}

The reason is not difficult to understand. Particles on circular orbits possess
only azimuthal velocity and their energy is entirely determined by Keplerian
rotation, whereas the plunging plasma also carries a substantial radial
component, so that the decelerated branch can deposit more negative energy into
the horizon at the same magnetization. In addition, velocities in the plunging
region approach the speed of light ($\hat{v}_{s}\to1$), which raises the Lorentz
factor significantly and further amplifies the energy per unit enthalpy. The
efficiency behaves in a similar way. Replacing the vertical axis by the
extraction efficiency $\eta=e^{\infty}_{+}/(e^{\infty}_{+}+e^{\infty}_{-})$
gives Fig.~\ref{fig:12}.

As Fig.~\ref{fig:12} shows, the efficiency peaks at about $1.089$ for the plunging
region and $1.020$ for circular orbits, the former being higher by about $7\%$.
The two peak positions again differ by about $0.1$, and both form a peak of
finite width above $\eta=1$ that falls rapidly outside. Comparing
Figs.~\ref{fig:11} and~\ref{fig:12}, the locations of high power are also those
of high efficiency: the two kinematics differ in the same direction in both total
amount and net gain, so the advantage of the plunging region is not obtained by
"carrying more but extracting less efficiently".

Finally we compare the power ratio of the plunging region with that of the BZ
mechanism. Using the expression of Sec.~\ref{subsec:power}, the parameters of
Fig.~\ref{fig:11} and a reconnection location $r=1.6$, which lies outside the
photon sphere and inside the ISCO so that both kinematics are defined, the
plunging power ratio is about $0.943$ and the circular one about $0.170$. The
former is more than five times the latter, so the plunging motion improves the
power ratio considerably.

Both values nevertheless lie below the BZ benchmark. This is consistent with
Table~\ref{tab:1}: at a moderate spin such as $a=0.9$ the BZ mechanism still
dominates, and the reconnection power exceeds BZ only for $a\gtrsim0.95$ (the
circular case already reaches $1.04$ in Table~\ref{tab:1}); since the plunging
power is higher, its threshold for surpassing BZ is correspondingly lower. For a
transverse comparison, the ModMax black hole yields minimum spins of $0.501$ for
circular orbits and $0.224$ for the plunging region under the same
criterion~\cite{Wang2026c}. Compared with the values $0.853$ and $0.29$ found
here, both cases show the same trend of a much lower threshold in the plunging
region, but the numerical values depend on the spacetime itself: the ModMax
threshold is controlled jointly by the charge $Q$ and the parameter $\gamma$,
whereas the ergosphere of the GK black hole is fixed by the magnetic charge
alone, so the structure of the two parameter spaces differs.

It should be noted that in the above calculations the prograde photon sphere lies
inside the ergosphere ($r_{\mathrm{ph}}<r_{E}$), so the cross-section is still
taken as $A_{in}\sim r_{E}^{2}-r_{\mathrm{ph}}^{2}$. If the spin decreases
further, the photon sphere moves outside the ergosphere and one must switch to
$A_{in}\sim r_{E}^{2}-r_{+}^{2}$, which also narrows the extractable window.

Even so, the very fact that the plunging region allows extraction at a spin as
low as $a\approx0.29$ is noteworthy: earlier circular-orbit analyses generally
required $a\gtrsim0.85$, and the efficiency of magnetic reconnection in plunging
plasma is sufficient to break this limit.

\section{Conclusions}
\label{sec:conclusion}

Working within the framework of nonlinear electrodynamics, we have studied the
feasibility of energy extraction via magnetic reconnection around a magnetically
charged rotating Ghosh-Kumar black hole and compared two plasma kinematics, the
circular orbit and the plunging region. Our main conclusions are as follows:

(1) In the zero-angular-momentum-observer frame the extraction conditions take a
unified form: the negative-energy criterion $e^{\infty}_{-}<0$ depends on the
spacetime geometry only through the lapse function $\alpha$, the frame-dragging
angular velocity $\omega^{\phi}$ and the shift parameter $\beta^{\phi}$, and
therefore holds for any stationary and axisymmetric metric. For the GK black
hole the ergosphere boundary is fixed by the magnetic charge alone,
$r_{E}=\sqrt{4M^{2}-q^{2}}$, independent of the spin; this makes the low-spin
behaviour of the metric clearly different from that of Kerr.

(2) For circular orbits the magnetic charge extends the allowed region on the
low-spin side only slightly: for $\sigma=100$ the minimum spin decreases from
$0.853$ at $q=0.1$ to $0.833$ at $q=0.3$. In contrast, its suppression of the
high-spin side is more pronounced, the maximum allowed spin falling from $0.995$
to $0.958$. The magnetic charge therefore does not unilaterally relax the
extraction conditions; it shifts the whole extractable parameter space towards
low spin. Both the power and the efficiency grow monotonically with $\sigma$,
while their peak positions hardly depend on $\sigma$ or $q$.

(3) For the plunging region the allowed region extends from the ISCO down to the
horizon and crosses the ergosphere boundary. For $\sigma=100$ the minimum spin
drops to $a\approx0.29$ ($q=0.1$) and $0.28$ ($q=0.3$), about one third of the
circular threshold. Notably, the magnetic charge has almost no influence on the
minimum spin of the plunging case ($0.29\to0.28$), its effect remaining
concentrated on suppressing the maximum spin. The low-spin advantage of the
plunging region thus originates mainly from the radial motion rather than from
the magnetic charge.

(4) At the same parameters the power and efficiency of the plunging region both
exceed those of circular orbits: the peak power rises from $0.065$ to $0.246$,
nearly a factor of four, and the peak efficiency from $1.020$ to $1.089$, the
peak position shifting inwards from $r\approx1.66$ to $r\approx1.55$. As for the
power ratio, at $a=0.9$ and $r=1.6$ the plunging region gives $P/P_{BZ}\approx0.943$
against $0.170$ for circular orbits, more than a factor of five larger. Although
both values lie below the BZ benchmark, which shows that BZ still dominates at
moderate and low spin, this ratio itself indicates that the plunging motion alone
can raise the extracted power by nearly an order of magnitude. Only when the spin
reaches $a\gtrsim0.95$ does the reconnection power exceed that of BZ.

Taken together, these results show that the magnetically charged rotating GK black hole
retains a considerable capacity for energy extraction at low spin, and that the
plunging region is especially favourable for efficient release: it lowers the
spin threshold required for extraction from the $0.85$ level to the $0.3$ level,
which offers a new possibility for explaining certain high-energy phenomena in
terms of nearly extremal low-spin black holes.

We have adopted the stationary axisymmetric assumption and a single-fluid
approximation, and have not considered the three-dimensional structure of the
reconnection, plasma instabilities or the time-dependent evolution of the
reconnection layer. In addition, the upper bound imposed on the field strength by
nonlinear electrodynamics may alter the conclusions in the highly magnetized
regime. Introducing a time-dependent reconnection layer and a self-consistent
electromagnetic field evolution in a massive magnetically charged black-hole
background is a direction worth pursuing.

\section*{Acknowledgments}
 This work was supported in part by the National Natural Science Foundation of China under Grant No.~12675078, the Sichuan Provincial Key Projects for Science-Education Integration under Grant No.~25LHJJ0097, and the Basic Scientific Research Operating Expenses Program of China West Normal University under Grant No.~2026kx007.


\end{document}